\documentclass[11pt,a4paper]{article}
\usepackage[T1]{fontenc}
\usepackage[utf8]{inputenc}
\usepackage{lmodern}
\usepackage{authblk}
\usepackage{microtype}
\usepackage{geometry}
\usepackage{amsmath,amssymb,mathtools,bm}
\usepackage{hyperref}
\usepackage{cite}
\usepackage{enumitem}
\usepackage{tensor}
\usepackage{graphics}
\usepackage{graphicx}
\usepackage{booktabs}
\hypersetup{colorlinks=true,linkcolor=blue,citecolor=blue,urlcolor=blue}

\newcommand{\Tr}{\operatorname{Tr}}

\newcommand{\MSbar}{\overline{\mathrm{MS}}}

\title{One-loop effective potential for the non-local scalar electrodynamics}
\author{M. J. Neves}
\affil{\it Departamento de F\'isica, Universidade Federal Rural do Rio de Janeiro,
BR 465-07, 23890-971, Serop\'edica, RJ, Brasil.}
\begin{document}
\maketitle

\begin{abstract}

We study the one-loop effective potential for the non-local scalar electrodynamics in which both the gauge and scalar kinetic sectors are modified by exponential 
operators that introduce two energy scales $\Lambda_{1}$ and $\Lambda_{2}$, respectively. The quadratic fluctuation operators are derived, including the ghosts contribution, and we express the one-loop potential as a convergent or dimensionally regulated momentum integral, depending on the relative non-local scales in the general $R_{\xi}$-gauge. A central result is that the non-local exponentials do not automatically render every one-loop contribution finite: when the non-local scales are the same in 
the gauge and scalar kinetic terms, they cancel in the transverse part. For unequal scales, ultraviolet convergence of the transverse contribution requires the condition $\Lambda_2 > \Lambda_1$ for the convention adopted here. When $\Lambda_{2} < \Lambda_{1}$, the effective potential is exponentially divergent and this is the regime in which the divergence is hard to control. For $\Lambda_{1}=\Lambda_{2}$, we use the minimal subtraction method for the renormalization of the effective potential and so the divergences are removed. The local limit and gauge dependence are discussed, and we provide a numerical prescription for the stability of the potential. 
We also report an explicitly specified dimensionless benchmark to illustrate the numerical size of the finite one-loop correction.

\end{abstract}


\section{Introduction}
\label{sec1}

Nonlocal extensions of field theories have attracted interest because differential operators can soften ultraviolet behavior while avoiding the additional 
poles commonly associated with the higher-derivative polynomial kinetic terms \cite{Pais50}. Nonlocal operators in the exponential form are a widely studied example 
in many models in the literature \cite{Tomboulis2015,Moffat26}. For gauge theories, the nonlocal 
operators must be gauge covariant, the gauge-fixing sector must be chosen consistently, and the ghost determinant must be retained \cite{Moffat1990,KleppeWoodard1992}.
In gravity theories, nonlocal extensions have applications that help 
in the aspect of renormalization \cite{Tomboulis1997,Modesto2012,BiswasGerwickKoivistoMazumdar2012}. In cosmology, 
models with higher-derivative modifications allow the investigation of singularities and the universe expansion \cite{BiswasMazumdarSiegel2006,Nardeli}. 
In particle physics, the nonlocal extension for the Standard Model (SM) was used to impose bounds on the nonlocal parameters using known results from 
Large Hadron Collider (LHC) \cite{Okada}. Furthermore, the Higgs mechanism and the spontaneous symmetry breaking (SSB) were investigated in refs. 
\cite{Gamma,ModestoJHEP}.      
The effective potential provides a useful diagnostic of radiative symmetry breaking and of the ultraviolet behavior of a model \cite{ColemanWeinberg1973,Jackiw1974}. In local scalar electrodynamics, the one-loop potential contains scalar and vector contributions and depends on the gauge parameter away from stationary points. The gauge dependence is constrained by the Nielsen identity, rather than being absent from the off-shell potential \cite{Nielsen1975,FukudaKugo1976}.
In this paper, we consider the nonlocal model for scalar electrodynamics (ED) in which a complex scalar field is coupled to an Abelian gauge field. 
Nonlocality appears only in the kinetic sectors, which carry exponential operators depending on two energy scales that damp the propagators in the ultraviolet regime. 
We calculate the effective potential at one-loop approximation when the complex scalar field is expanded around a constant scalar background. Particular attention 
is paid to the transverse gauge determinant, since its ultraviolet behavior depends on the relative scales in the two kinetic sectors. The contribution of ghosts is 
included in the $R_{\xi}$-gauge fixing. The nonlocal scales play a fundamental role in controlling of ultraviolet divergences, that by condition of these scales,
the effective potential at one loop is finite, and it does not depend on any renormalization scheme.    
The paper is organized as follows : In section (\ref{sec2}), we apply non-local scalar ED in the effective potential formalism. 
Section (\ref{sec3}) is dedicated to the calculation of the effective potential and it 
renormalization when the nonlocal scales are equal. In the section (\ref{sec4}), we show the numerical results from section 
(\ref{sec3}). The conclusions are presented in the section (\ref{sec5}).

We adopt the natural units of $\hbar=c=1$, where the Euclidean space $4D$ is used throughout the paper.

\section{The non-local scalar electrodynamics}
\label{sec2}
We work in four-dimensional Euclidean space for the functional determinants, 
using the known standard background-field and Gaussian-determinant methods as shown in the refs. 
\cite{Jackiw1974,Abbott1981}. The Euclidean action for the non-local scalar ED is set by
\begin{align}
S_E[\,A^{\mu},\phi^{\ast},\phi\,] = \int d^4x_{E} \, \bigg[ \, \frac{1}{4} \, F_{\mu\nu}\, \mbox{e}^{-\frac{\Box_E}{\Lambda_1^2}} F_{\mu\nu}
+(D_\mu\phi)^{\ast}\, \mbox{e}^{-\frac{{\mathcal D}_{E}^2}{\Lambda_2^2}} \,D_\mu\phi+V(\phi^{\ast},\phi) \, \bigg] \; ,
\label{eq:action}
\end{align}
where $F_{\mu\nu}=\partial_\mu A_\nu-\partial_\nu A_\mu$ is the EM field strength tensor, $D_\mu=\partial_\mu+i \, e \, A_\mu$ 
is the covariant derivative operator with the coupling constant $(e)$, the non-locality introduces the operators $\mbox{e}^{-\frac{\Box_E}{\Lambda_1^2}}$ 
and $\mbox{e}^{-\frac{\mathcal{D}_{E}^2}{\Lambda_2^2}}$ with the scales $\Lambda_{1}$ and $\Lambda_{2}$ that have mass dimension, 
$\mathcal{D}_{E}^2$ denotes the squared of covariant derivative operator, {\it i. e.}, 
$\mathcal{D}_{E}^2=D_{\mu}D_{\mu}$, $V(\phi^{\ast},\phi)=m^2\,\phi^{\ast}\phi+\frac{\lambda}{2}\,(\phi^{\ast}\phi)^2$ 
is the scalar potential with two real parameters $m^2$ and $\lambda$. For the quadratic terms in fields, 
we have $\mathcal{D}_{E}^2\equiv\Box_{E}$, without the presence of the gauge field. The limits $\Lambda_{1} \rightarrow \infty$ and 
$\Lambda_{2} \rightarrow \infty$ in (\ref{eq:action}) recover the usual scalar ED. Notice that, in the low energy regime, the non-local exponential 
operators are approximated by   
\begin{eqnarray}
\mbox{e}^{-\frac{\Box_E}{\Lambda_1^2}} \simeq 1-\frac{\Box_E}{\Lambda_1^2}
\quad \mbox{and} \quad 
\mbox{e}^{-\frac{\mathcal{D}_{E}^2}{\Lambda_2^2}} \simeq 1-\frac{D_{\mu}D_{\mu}}{\Lambda_2^2} \; ,
\end{eqnarray}
where the model (\ref{eq:action}) is reduced to {\it Lee-Wick scalar ED} in Euclidean spacetime, and the scales $\Lambda_{1}$ and $\Lambda_{2}$ 
are interpreted as the Lee-Wick masses for the gauge and scalar fields, respectively. 

In the functional formalism from QFT, the generating function for connected Green functions in Euclidean space is defined by $W[J]=\ln Z[J]$, in which 
$Z[J]$ is the generating functional for all Green functions. The effective action is constructed from the Legendre transformation : 
\begin{eqnarray}
\Gamma[\phi_{c}]=-\,W[J]+\int d^4x_{E} \, J(x_{E}) \, \phi_{c}(x_{E}) \; ,
\end{eqnarray}
where the {\it classical field} is given by $\phi_{c}(x_E)=\delta W[J]/\delta J(x_E)$. 
The scalar potential acquires a vacuum expectation value (VEV) given by $v=|\phi_{0}|=\sqrt{-m^2/\lambda}$ for $m^2<0$ that contains the stable equilibrium 
points. We expand the scalar potential around a constant real background
\begin{equation}
\phi(x_E)=\frac{1}{\sqrt{2}} \left[ \, \phi_{c}+h(x_E)+i\,\chi(x_E) \, \right] \; ,
\label{eq:split}
\end{equation}  
where $\phi_{c}$ is the classical field that when evaluated at the minimum, coincides with the VEV, $h$ and $\chi$ are real scalar functions. 
In effective potential formalism, the calculus at one loop requires only the quadratic terms in the action that are proportional to $\hbar$, 
that automatically cancel with $\hbar^{-1}$ from the definition of the generating functional, for more details see the ref. \cite{peskin}. 
Thereby, if we substitute (\ref{eq:split}) in the action (\ref{eq:action}), the quadratic terms in the non-local Lagrangian density are
\begin{subequations}
\begin{align}
{\cal L}^{(2)}_{scalar} &= \frac{1}{2}\,\partial_{\mu}h \, \mbox{e}^{-\frac{\Box_{E}}{\Lambda_2^2}} \partial_{\mu}h 
+\frac{1}{2} \, \left(\partial_{\mu}\chi+e\,\phi_{c}\,A_{\mu}\right) \mbox{e}^{-\frac{\Box_{E}}{\Lambda_2^2}} \left(\partial_{\mu}\chi+e\,\phi_{c}\,A_{\mu}\right)
\nonumber \\
&
+\frac{1}{2} \, M_{h}^2(\phi_c) \, h^2+\frac{1}{2} \, M_{\chi}^2(\phi_c) \, \chi^2 \; ,
\label{L2scalar}
\\
{\cal L}^{(2)}_{gauge} &= \frac{1}{4} \, F_{\mu\nu} \, \mbox{e}^{-\frac{\Box_{E}}{\Lambda_1^2}} F_{\mu\nu}+\frac{1}{2} \, M^2_{A}(\phi_c) \, A_{\mu} \, \mbox{e}^{-\frac{\Box_{E}}{\Lambda_2^2}} A_{\mu} 
\; , 
\label{L2gauge}
\end{align}
\end{subequations}
where we have defined the masses at the tree level in terms of $\phi_c$ 
\begin{align}
M_h^2(\phi_{c}) &=m^2+\frac{3\lambda}{2}\,\phi_{c}^2 
\quad , \quad
M_\chi^2(\phi_c)=m^2+\frac{\lambda}{2}\,\phi_{c}^2 
\quad , \quad
M_A^2(\phi_{c})=e^2 \, \phi_{c}^2 \; .
\label{eq:masses}
\end{align}
The mixing term of $A_{\mu}$-$\chi$ in (\ref{L2gauge}) is canceled if we introduce the $R_\xi$ gauge-fixing lagrangian
\begin{equation}
{\cal L}_{gf}=\frac{1}{2\xi}
\left(\partial_\mu A_\mu+\xi \, e \, \phi_{c} \, \chi\right) \mbox{e}^{-\frac{\Box_{E}}{\Lambda_2^2}} \left(\partial_\nu A_\nu+\xi \, e \, \phi_{c} \, \chi\right) \; ,
\label{eq:gaugefix}
\end{equation}
for a $\xi$-gauge parameter. Thus, we will obtain the result of the effective potential for any $\xi$-parameter. 

%

Using the Fourier transform for scalars and gauge fields, the quadratic action in the Euclidean momentum space is given by
\begin{equation}
S_{E}^{(2)}=\frac{1}{2} \int \frac{d^4p_{E}}{(2\pi)^4} \left[ \, h(-p_E) \, {\cal O}_{h}(p_{E}) \, h(p_E) + \chi(-p_E) \, {\cal O}_{\chi}(p_{E}) \, \chi(p_E) + 
A_{\mu}(-p_{E}) \, {\cal O}_{\mu\nu}(p_{E}) \, A_{\nu}(p_{E}) \, \right] \; ,
\end{equation}
where the functions of $p_E^{\mu}$-momentum are given by
\begin{subequations}
\begin{align}
\mathcal O_h(p_{E})&=p_{E}^2\,K_2(p_{E}^2)+M_h^2(\phi_c) \; , 
\label{eq:Oh} \\
\mathcal O_\chi(p_E)&=K_2(p_{E}^2)\big[\,p_{E}^2+\xi \, M_A^2(\phi_c)\,\big]+M_\chi^2(\phi_c) \; , 
\label{eq:Ochi} \\
\mathcal O^A_{\mu\nu}(p_E)&=
\mathcal O_T(p_{E}) \, P^T_{\mu\nu}+\mathcal O_L(p_{E}) \, P^L_{\mu\nu} \; ,
\end{align}
\end{subequations}
with
\begin{subequations}
\begin{align}
\mathcal O_T(p_{E})&=p_{E}^2 \, K_1(p_{E}^2)+M_A^2(\phi_c) \, K_2(p_{E}^2) \; ,
\label{eq:OT}
\\
\mathcal O_L(p_{E})&=K_2(p_{E}^2) \left[\frac{p_{E}^2}{\xi}+M_A^2(\phi_c)\right] \; ,
\label{eq:OL}
\end{align}
\end{subequations}
and the projectors in the gauge sector, as usual,
\begin{equation}
P^T_{\mu\nu}=\delta_{\mu\nu}-\frac{p_{E\mu} \, p_{E\nu}}{p_{E}^2}
\quad , \quad
P^L_{\mu\nu}=\frac{p_{E\mu} \, p_{E\nu}}{p_{E}^2} \; ,
\end{equation}
that satisfy the relations $P^T_{\mu\alpha}P^T_{\alpha\nu}=P^T_{\mu\nu}$ , $P^L_{\mu\alpha}P^L_{\alpha\nu}=P^L_{\mu\nu}$ , and $P^T_{\mu\alpha}P^L_{\alpha\nu}=0$.
The $K_{i}$-functions set the non-local operators in the momentum space with the substitution $\Box_E\to -p_{E}^2$, namely, we have 
$K_i(p_{E}^2)=\exp(p_{E}^2/\Lambda_i^2)$, with $i=1,2$. The gauge $R_{\xi}$ introduces ghosts in the functional integration such that the corresponding 
kinetic function in the momentum space is
%
%
%

\begin{equation}
\mathcal O_{\mathrm{gh}}(p_{E})=p_{E}^2+\xi \, M_A^2(\phi_c) \; ,
\label{eq:Oghost}
\end{equation}
in which the nonlocal exponential function was absorbed in the Faddeev--Popov determinant inside the functional integration. 
The ghost is complex Grassmann-valued, as in the Faddeev--Popov construction \cite{FaddeevPopov1967}, and therefore contributes 
with $-\Tr\ln\mathcal O_{\mathrm{gh}}$ to the one-loop effective action. The corresponding propagators are read as
\begin{subequations}
\begin{align}
G_h(p_{E})&=\frac{1}{p_{E}^2 \, K_2(p_{E})+M_h^2(\phi_c)} \; ,
\\
G_\chi(p_{E})&=\frac{1}{ \left[ \, p_{E}^2+\xi \, M_A^2(\phi_c) \, \right] K_{2}(p_{E})+M_\chi^2(\phi_c)} \; ,
\\
G^A_{\mu\nu}(p_{E})&=
\frac{P^T_{\mu\nu}}{p_{E}^2 \, K_1(p_{E})+M_A^2(\phi_{c}) \, K_2(p_{E})}
+\frac{P^L_{\mu\nu}}{K_2(p_{E})\left[ \, p_{E}^2/\xi+M_A^2(\phi_c) \, \right]} \; ,
\\
G_{\mathrm{gh}}(p_{E})&=\frac{1}{p_{E}^2+\xi \, M_A^2(\phi_c)} \; ,
\end{align}
\end{subequations}
in which we can observe that in the ultraviolet regime, the inverse of all non-local factors decay exponentially and the propagators go to zero quickly.  
The functional integration yields the one-loop contribution to the effective action 
\begin{align}
\Gamma_E^{(1)}={}&\frac12\Tr\ln\mathcal O_h
+\frac12\Tr\ln\mathcal O_\chi
+\frac12\Tr\ln\mathcal O_A
-\Tr\ln\mathcal O_{\mathrm{gh}} \; .
\label{eq:Gamma1}
\end{align}
In four dimensions, the gauge operator has three transverse eigenvectors and one longitudinal eigenvector, thus we write
\begin{align}
\frac{\Gamma_E^{(1)}}{\mathcal V_4}=V_{1}=\int\frac{d^4p_{E}}{(2\pi)^4}\bigg[ \, 
&\frac12\ln\mathcal O_h+\frac12\ln\mathcal O_\chi
+\frac32\ln\mathcal O_T+\frac12\ln\mathcal O_L
-\ln\mathcal O_{\mathrm{gh}} \, \bigg] \; ,
\label{eq:V1raw}
\end{align}
where $\mathcal V_4$ is the volume for the Euclidean spacetime $4D$. The longitudinal and ghost determinants combine as
\begin{equation}
\frac12\ln\mathcal O_L-\ln\mathcal O_{\mathrm{gh}}
=\frac12\ln K_2-\frac12\ln(p_{E}^2+\xi M_A^2)-\frac12\ln\xi \; ,
\end{equation}
in which the last term does not depend on the $\phi_{c}$-classical field. Thereby, only differences depending on $\phi_{c}$ 
are relevant for the shape of the effective potential. We define the variation $\Delta V_1(\phi_{c})=V_1(\phi_{c})-V_1(0)$, 
and discard the terms that are $\phi_c$-independent. The result is
\begin{align}
\Delta V_1(\phi_{c})=\frac{1}{2} \int\frac{d^4p_{E}}{(2\pi)^4} \, \bigg\{&
\ln\left[ \, \frac{p_{E}^2 \, K_2(p_{E})+M_h^2(\phi_c)}{p_{E}^2\,K_2(p_{E})+m^2} \, \right]
+\ln\left[\, \frac{K_2(p_{E})\left(\,p_{E}^2+\xi\, M_A^2(\phi_c)\,\right)+M_\chi^2}{p_{E}^2 \, K_2(p_{E})+m^2} \, \right]
\nonumber \\
&-\ln\left[1+\frac{\xi \, M_A^2(\phi_c)}{p_{E}^2}\right]
+3\,\ln\left[\,1+\frac{M_A^2(\phi_{c}) \, K_2(p_{E})}{p_{E}^2 \, K_1(p_{E})}\,\right]
\bigg\} \; ,
\label{eq:DeltaV}
\end{align} 
whose effective potential at one loop has the contribution
\begin{eqnarray}
V_{eff}(\phi_{c})=\frac{1}{2} \, m^2\, \phi_c^2+\frac{\lambda}{8} \, \phi_{c}^4+\Delta V_1(\phi_{c}) \; .
\end{eqnarray}
The contribution at one loop $\Delta V_1(\phi_{c})$ contains both the parameters $\Lambda_{1}$ and $\Lambda_{2}$, where divergences may appear depending 
on the conditions imposed on these parameters. We discuss these aspects in the next section.



\section{Regularization and renormalization of the effective potential}
\label{sec3}

We start the analysis of the contribution (\ref{eq:DeltaV}) in the ultraviolet regime. For the large momentum, the scalar determinant has the behaviour
\begin{equation}
\ln\left[\, \frac{p_{E}^2\,K_2(p_{E})+M_h^2(\phi_c)}{p_{E}^2 \, K_2(p_{E})+m^2} \, \right]
\simeq \left[ \, \frac{M_h^2(\phi_c)-m^2}{p_{E}^2} \, \right] \, e^{-p_{E}^2/\Lambda_2^2}
+{\cal O}\left(\, p_{E}^{-4} \, e^{-2p_{E}^2/\Lambda_2^2} \,\right) \; ,
\end{equation}
which is exponentially suppressed. In the longitudinal and ghost combination, the leading term $\xi \, M_A^2(\phi_c)/p_{E}^2$ cancels, 
leaving the following expression
\begin{eqnarray}
\ln\left[\, \frac{K_2(p_{E})(p_{E}^2+\xi \, M_A^2(\phi_{c}))+M_\chi^2(\phi_c)}{p_{E}^2 \, K_2(p_{E})+m^2} \, \right]
-\ln\left[ \, 1+\frac{\xi \, M_A^2(\phi_c)}{p_{E}^2} \, \right]
\nonumber \\
\simeq \left[ \, \frac{M_\chi^2(\phi_c)-m^2}{p_{E}^2} \, \right] e^{-p_{E}^2/\Lambda_2^2}
+{\cal O}\left(\,p_{E}^{-4} \, e^{-2p_{E}^2/\Lambda_2^2}\,\right) \; .
\end{eqnarray}
The transverse contribution is
\begin{equation}
\Delta V_T^{(1)}(\phi_c)
=\frac{3}{2} \int\frac{d^4p_{E}}{(2\pi)^4} \, 
\ln\left\{ \, 1+\frac{M_A^2(\phi_{c})}{p_{E}^2} \,
\exp\left[ \, p_{E}^2\left(\frac{1}{\Lambda_2^2}-\frac{1}{\Lambda_1^2}\right) \, \right] \, \right\} \; ,
\label{eq:transverse}
\end{equation}
that opens the discussion for the three situations :
\begin{enumerate}
\item If $\Lambda_2>\Lambda_1$, the exponential function in eq.~\eqref{eq:transverse} is negative, and the transverse integral is ultraviolet convergent.
\item If $\Lambda_2=\Lambda_1$, the exponential factors cancel, and the transverse determinant has the usual logarithmic ultraviolet divergence 
of a local massive gauge field.
\item If $\Lambda_2<\Lambda_1$, the argument of the logarithm grows exponentially at large momentum. The Euclidean integral is not ultraviolet 
convergent and the simple local counterterm analysis used below is not sufficient.
\end{enumerate}
The contributions of the scalars, longitudinal and ghost sectors are finite at $D=4$ due to the exponential decays 
in the ultraviolet regime. Making the variable transformation $s=p_{E}^2$, we reduce these integrals to 
\begin{subequations}
\begin{align}
\Delta V_h(\phi_{c},\Lambda_2) &=\frac{1}{32\pi^2} \, {\cal F}(\phi_{c},\Lambda_2)  \; ,
\label{eq:DeltaVh}
\\
\Delta V_{L+gh}(\phi_{c},\Lambda_2)&=\frac{1}{32\pi^2} \, {\cal H}(\phi_{c},\Lambda_2) \; ,
\label{eq:DeltaVLghost}
\end{align} 
\end{subequations}
where the functions ${\cal F}$ and ${\cal H}$ of the classical field are defined by
\begin{subequations}
\begin{align}
{\cal F}(\phi_{c},\Lambda_{2}) &= \int_{0}^{\infty} ds \, s \, \ln\left[ \, \frac{s\,e^{s/\Lambda_{2}^2}+M_h^2(\phi_c)}{s\, e^{s/\Lambda_{2}^2}+m^2} \, \right] \; ,
\label{intF}
\\
{\cal H}(\phi_{c},\Lambda_{2}) &= \int_{0}^{\infty} ds \, s \, \ln\left\{\, \frac{\left[\,s+\xi\, M_A^2(\phi_c)\,\right]e^{s/\Lambda_{2}^2}+M_\chi^2(\phi_c)}{ \left(s \, e^{s/\Lambda_{2}^2}+m^2\right)\left[1+\xi\,M_{A}^2(\phi_c)/s\right]} \, \right\} \; ,
\label{intH}
\end{align}
\end{subequations}
neither of which has analytical solution. Notice that these contributions depend on the $\Lambda_2$-scale that works as a natural regulator of the integrals.
When $\Lambda_2 \rightarrow \infty$, the exponential factors go to one, and the corresponding integrals diverge.
In the case of $\Lambda_2>\Lambda_1$, the transversal contribution is finite, and the dimensional regularization is not necessary. This contribution is  
\begin{align}
\Delta V_T(\phi_{c})=\frac{3}{16\pi^2} \, \int_{0}^{\infty} dp_{E} \, p_{E}^3 
\, \ln\left[\,1+\frac{M_A^2(\phi_{c})}{p_{E}^2}\, e^{-a\,p_{E}^2}  \right] \; ,
\label{eq:DeltaVTLambda2>Lambda1}
\end{align} 
where $a=(\Lambda_2^{2}-\Lambda_{1}^{2})/(\Lambda_{1}^{2}\,\Lambda_{2}^{2})>0$. The integral (\ref{eq:DeltaVTLambda2>Lambda1}) does not have 
analytical solution, but it can be simplified with the variable transformation $u=a\,p_{E}^2$ :
\begin{align}
\Delta V_T(\phi_{c})=\frac{3}{32\pi^2\,a^2} \, {\cal J}(\phi_c) \; ,
\label{eq:DeltaVTLambda2>Lambda1result}
\end{align} 
where the $ {\cal J}(\phi_c)$-function is defined by
\begin{eqnarray}\label{intJ}
 {\cal J}(\phi_c) = \int_{0}^{\infty} du \, u \, 
\, \ln\left(\,1+a\,\frac{e^2 \, \phi_{c}^2}{u} \, e^{-u} \, \right) \; .
\end{eqnarray}
This function can be determinated numerically. Thereby, the regularized effective potential for $\Lambda_{2}>\Lambda_{1}$ has the result
\begin{eqnarray}\label{VeffLambda2>Lambda1}
\left.V_{eff}(\phi_{c}) \right|_{\Lambda_2>\Lambda_1}=\frac{1}{2} \, m^2\, \phi_c^2+\frac{\lambda}{8} \, \phi_{c}^4 
+ \frac{1}{32\pi^2} \, {\cal F}(\phi_{c},\Lambda_{2}) + \frac{1}{32\pi^2} \, {\cal H}(\phi_{c},\Lambda_2) + \frac{3}{32\pi^2\,a^2} \, {\cal J}(\phi_c) \; ,
\end{eqnarray}
that is totally finite at $D=4$, and there is no field-dependent ultraviolet pole generated at this one-loop order within the specified quadratic-background calculation. 
This statement concerns the effective potential only, and it does not establish all-order renormalizability of the full nonlocal gauge theory.
For the case of $\Lambda_{1}=\Lambda_2=\Lambda$, the transverse contribution has the standard logarithmic divergence in the field-dependent part.
As usual, the dimensional regularization introduces a $D$-parameter in the momentum integration such that
\begin{equation}
\int\frac{d^4p_{E}}{(2\pi)^4} \, \longrightarrow \, 
\mu^{4-D}\int\frac{d^{D}p_{E}}{(2\pi)^{D}} \; ,
\label{eq:dimreg}
\end{equation}
where $\mu$ is an arbitrary energy scale, and we expand around the fourth dimension by $D=4-2\epsilon$, with $\epsilon \rightarrow 0$. 
The regularized contribution is 
\begin{equation}
\left.
\Delta V_T^{(1)}(\phi_c,D)\right|_{\Lambda_{1}=\Lambda_2=\Lambda}
=\frac{D-1}{2} \, \mu^{4-D} \int\frac{d^{D}p_{E}}{(2\pi)^D} \, 
\ln\left[\,1+\frac{M_A^2(\phi_{c})}{p_{E}^2}\,\right] \; ,
\end{equation}
and using the standard dimensional regularization techniques \cite{peskin}, the result is  
\begin{equation}\label{DeltaV1TLambdaD}
\left. 
\Delta V_T^{(1)}(\phi_c,D)\right|_{\Lambda}
=-\frac{(D-1)}{2} \, \mu^{4-D} \, \frac{\left( \, e^2\,\phi_{c}^2 \, \right)^{D/2}}{(4\pi)^{D/2}} \, \Gamma\left(-\frac{D}{2} \right) \, \; ,
\end{equation}
that is valid for $\mbox{Re}[D]\neq \left\{ \, 2 \, , \, 4 \, , \, 6 \, ,\ldots \, \right\}$. Expanding (\ref{DeltaV1TLambdaD}) for $D=4-2\epsilon$, 
with $\epsilon \rightarrow 0$, we obtain
\begin{eqnarray}
\left. \Delta V_T^{(1)}(\phi_c,\epsilon) \right|_{\Lambda} =\frac{3 \, e^4\,\phi_c^4}{64 \pi^2}\left[ \, -\frac{1}{\epsilon}+\gamma_{E}+\ln\left( \frac{e^2\,\phi_{c}^2}{4\pi\,\mu^2} \right) -\frac{5}{6} \, \right] + {\cal O}(\epsilon) \; .
\end{eqnarray}
The pole is canceled by the quartic counterterm associated with $V_0 \supset \lambda \, \phi_c^4/8$ from effective potential at tree level. 
The required counterterm is
\begin{equation}
\delta\lambda=\frac{3e^4}{8\pi^2} \left[ \, \frac{1}{\epsilon}-\gamma_E+\ln(4\pi) \, \right] \; ,
\label{eq:dlambda}
\end{equation}
where $\gamma_{E}=0.577$ is the Euler-Mascheroni constant, and the renormalized part after the subtraction in the $\MSbar$ scheme is
\begin{equation}
\left. \Delta V_{T,\mathrm{ren}}^{(1)}(\phi_c) \right|_{\Lambda}
=\frac{3\,e^4\,\phi_{c}^4}{64\pi^2}
\left[ \, \ln\left(\frac{e^2 \, \phi_{c}^2}{\mu^2}\right)-\frac{5}{6} \, \right] \; .
\label{eq:Vtransren}
\end{equation}
The sign of the counterterm in the bare-to-renormalized relation is chosen to cancel the pole in the effective potential. The finite scalar part remains as the convergent integral in eqs. \eqref{eq:DeltaVh} and \eqref{eq:DeltaVLghost}, with the transverse term removed from that integral and replaced by \eqref{eq:Vtransren}. 
The result for the renormalized effective potential when $\Lambda_{1}=\Lambda_{2}=\Lambda$ reads as
\begin{equation}\label{VeffLambdaresult}
\left. V_{eff}(\phi_{c}) \right|_{\Lambda}=\frac{1}{2} \, m^2\, \phi_c^2+\frac{\lambda}{8} \, \phi_{c}^4 
+ \frac{1}{32\pi^2} \, {\cal F}(\phi_{c},\Lambda) + \frac{1}{32\pi^2} \, {\cal H}(\phi_{c},\Lambda) + \frac{3\,e^4\,\phi_{c}^4}{64\pi^2}
\left[ \, \ln\left(\frac{e^2 \, \phi_{c}^2}{\mu^2}\right)-\frac{5}{6} \, \right] \; .
\end{equation}
This result is finite and written in terms of all the physical parameters of the model. In the next section, 
we obtain the numerical results for (\ref{VeffLambda2>Lambda1}) and (\ref{VeffLambdaresult}) showing the stable 
equilibrium points and the effective masses for the scalar fields that are corrected by the quantum corrections to 
the effective potential.

\section{Numerical results}
\label{sec4}
\begin{figure}[htbp]
	\centering
	\begin{minipage}[b]{0.48\textwidth}
		\centering
		\includegraphics[width=\textwidth]{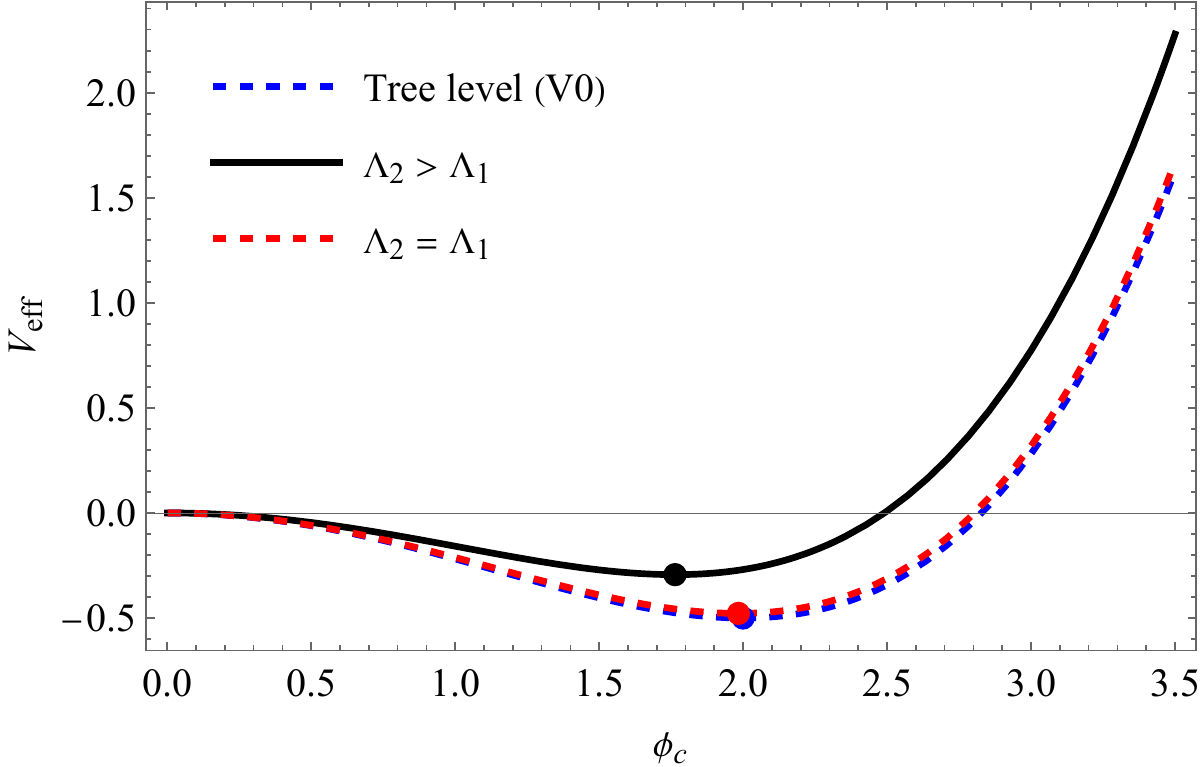}
	\end{minipage}
\hspace{0.3cm}
	\begin{minipage}[b]{0.48\textwidth}
		\centering
		\includegraphics[width=\textwidth]{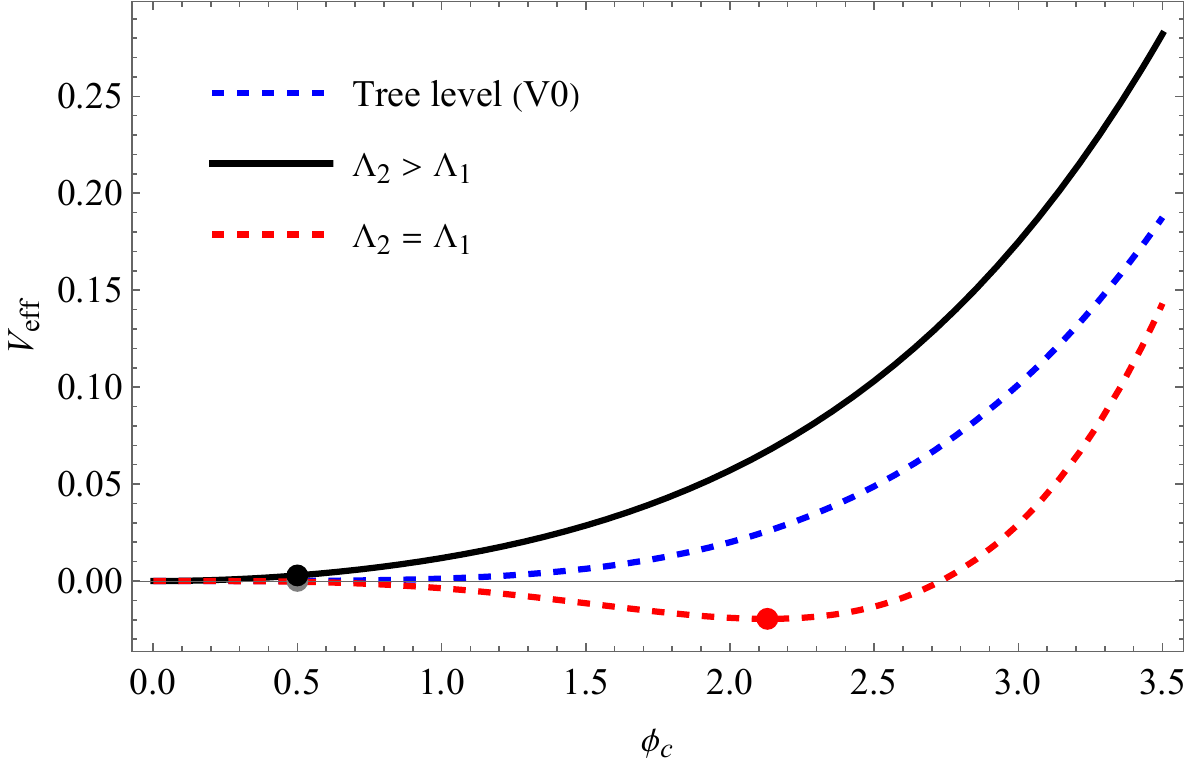}
	\end{minipage}
	\caption{The one-loop effective potential versus $\phi_{c}$. Left panel : We use the parameters $m^2=-0.5$, $\lambda=0.25$, 
 $e=0.3$, $\Lambda_{2}=6$, $\Lambda_{1}=2$ and $\mu=2$. Right panel : We use $m^2=0$, $\lambda=0.01$, 
 $e=0.8$, $\Lambda_{2}=4$, $\Lambda_{1}=2$ and $\mu=2$. The black line sets the effective potential for $\Lambda_{2}>\Lambda_1$, 
 the blue dashed line is the effective potential at tree level, and the red dashed line means the case of $\Lambda_{1}=\Lambda_2$. } 
	\label{fig1}
\end{figure}

The one-loop effective potential results for the cases $\Lambda_2 > \Lambda_{1}$ in (\ref{VeffLambda2>Lambda1}), and for $\Lambda_1=\Lambda_{2}=\Lambda$ in (\ref{VeffLambdaresult}) require numerical solutions due to the integrals (\ref{intF})-(\ref{intH})-(\ref{intJ}). We start with the normalized expression for the 
effective potential to highlight the stable minimum with :
\begin{eqnarray}\label{Veffnorm}
V_{eff}^{norm}(\phi_{c})=V_{eff}(\phi_{c})-V_{eff}(\phi_{c}=0.001) \; ,
\end{eqnarray}
in which the results are reproduced in the Feynman gauge $(\xi=1)$. The numerical results of (\ref{Veffnorm}) as function of the $\phi_{c}$-classical field
are illustrated in the figure (\ref{fig1}). The blue dashed line means the effective potential at tree level, that we denote by 
$V_{eff}^{(0)}=\frac{1}{2} \, m^2\, \phi_c^2+\frac{\lambda}{8} \, \phi_{c}^4$. The black line sets the normalized 
effective potential (\ref{VeffLambda2>Lambda1}), whereas the red dashed line is the result (\ref{VeffLambdaresult}) with the normalization (\ref{Veffnorm}).    
\hspace{0.1cm}

In the left figure, we choose the values of $m^2=-0.5$, $\lambda=0.25$, 
$e=0.3$, $\Lambda_{2}=6$ (in energy scale), $\Lambda_{1}=2$ and $\mu=2$ for the parameters of the model. In this case, we observe the stable 
equilibrium points for the three potentials, where the case $\Lambda_{2}>\Lambda_{1}$ appears with curve slightly higher than the others 
due to the last term in (\ref{VeffLambda2>Lambda1}). For the right panel, we choose $m^2=0$, $\lambda=0.01$, 
$e=0.8$, $\Lambda_{2}=4$, $\Lambda_{1}=2$ and $\mu=2$, where only the case $\Lambda_{1}=\Lambda_{2}$ shows a stable minimum for the effective potential. 
The minimum condition fixes the arbitrary $\mu$-scale in terms of the VEV $(v)$ over $\sqrt{2}$ :
\begin{eqnarray}\label{minimumcond}
\left. \frac{dV_{eff}}{d\phi_{c}} \right|_{\phi_{c}=v_{c}} = 0 \; , 
\end{eqnarray}
where we find $\phi_{\min}=v_{c}=v/\sqrt{2}$ as function of $\mu$-parameter. The effective mass for the $h$-scalar field is obtained by the expression :
\begin{eqnarray}
\left. (m_{h}^{eff})^{2}=\frac{d^2V_{eff}}{d\phi_{c}^2} \right|_{\phi_c=v_c} \; ,
\end{eqnarray}
where the classical field is evaluated at the minimum (VEV). The effective mass for $\chi$-scalar field is given by
\begin{eqnarray}\label{meffchi}
\left. (m_{\chi}^{eff})^{2}=\frac{d^2V_{eff}(\rho)}{d\chi^2} \right|_{h=\chi=0,\phi_c=v_c} \; ,
\end{eqnarray}
in which the modulus of the parametrization (\ref{eq:split}) is defined by $\rho=\sqrt{(\phi_{c}+h)^2+\chi^2}$, and the 
effective potential can be written as function of $\rho$. Fixing $h=0$, $\rho=\sqrt{\phi_{c}^2+\chi^2}$, and for small 
fluctuations of $\chi$, the effective potential is   
\begin{eqnarray}
V_{eff}(\rho)=V_{eff}(\phi_c)+\frac{1}{2\phi_c}\frac{dV_{eff}}{d\phi_c} \, \chi^2 + {\cal O}(\chi^4) \; .
\end{eqnarray}
Using the relation (\ref{meffchi}) and the minimum condition (\ref{minimumcond}), we conclude
\begin{eqnarray}
\left. (m_{\chi}^{eff})^{2}= \frac{1}{\phi_c}\frac{dV_{eff}}{d\phi_c} \right|_{\phi_c=v_c}=0 \; , 
\end{eqnarray}
for both cases $\Lambda_{2}>\Lambda_{1}$ and $\Lambda_{1}=\Lambda_{2}$. Since $\chi$-scalar is a Goldstone boson, no
mass is generated for $\chi$ at the minimum, and the non-locality does not modify this condition.  

%

\begin{table}[t]
\centering
\renewcommand{\arraystretch}{1.4} 
\begin{tabular}{|ccccc|}
\hline
\text{Effective potential} & $\phi_{\min}=v_c$ & $V_{\min}$ & $m_{h}^{eff}$ & $m_{\chi}^{eff}$\\
\hline
$V_{eff}^{(0)}$ & $2.0$ & $-0.5$ & $1.0$ & $0$ \\
$\left. V_{eff} \right|_{\Lambda_{2}>\Lambda_{1}}$ & $1.75$ & $-0.29$ & $0.87$ & $0$\\
$\left. V_{eff} \right|_{\Lambda}$ & $1.98$ & $-0.47$ & $0.98$ & $0$\\
\hline
\end{tabular}
\caption{Illustrative one-loop numerical benchmark for the parameters used in the figure (\ref{fig1}) (Left panel). 
The minimum $\phi_{\min}=v_{c}$ is expressed in energy units.}
\label{table}
\end{table}

\begin{figure}[htbp]
\hspace{-1.0cm}
\includegraphics[width=1.05\textwidth]{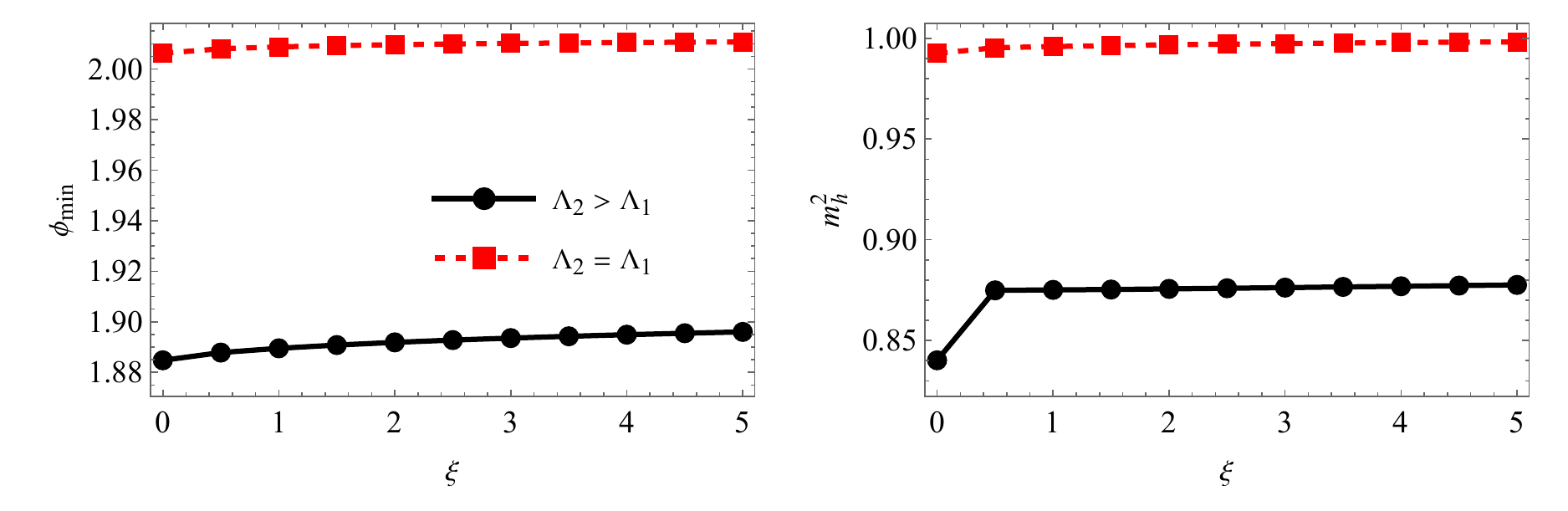}
\caption{Left panel : The minimum for classical field (VEV) as function of the gauge parameter. Right panel : The effective mass for the radial $h$-field 
as function of the gauge parameter.}
\label{fig2}
\end{figure}

The numerical benchmark for the minimum stable (VEV) and for the effective $h$-scalar mass are illustrated in the table (\ref{table}) associated with the 
three effective potentials : i) the classical $V_{eff}^{(0)}$, ii) the one-loop effective potential $V_{eff} \, (\Lambda_2>\Lambda_1)$, and iii) the case of 
$V_{eff} \, (\Lambda_1=\Lambda_2)$. These results show numerical data related to left panel in the figure (\ref{fig1}). The figure (\ref{fig2}) shows 
the minimal $\phi_{\min}$ and the effective mass of the $h$-scalar squared as functions of the $\xi$-gauge parameter for the cases of 
$\Lambda_{2} > \Lambda_1$ (black line) and $\Lambda_{1}=\Lambda_{2}$ (red line).

\section{Conclusions}
\label{sec5}
In this paper, we have obtained the one-loop effective potential for a nonlocal Abelian scalar gauge model set by exponential operators in both the gauge and scalar kinetic sectors. The non-locality introduces two energy scales that we denoted by $\Lambda_{1}$ for the gauge sector, and $\Lambda_{2}$ for the scalar sector. The background expansion for the scalar field around the classical field yields the radial, angular, transverse-vector, longitudinal-vector, and ghost operators as quadratic contributions. Using the technics of the functional quantization, the effective action formalism defines the effective potential at one loop whose determinants in the kinetic sector 
lead to the compact integral in the eq. \eqref{eq:DeltaV}. The ultraviolet regime shows that the nonlocal scales work as a natural regulator : the full field-dependent potential is finite for the condition $\Lambda_2 > \Lambda_1$, whereas in the case of $\Lambda_{1}=\Lambda_{2}$ (equal scales) leaves the standard transverse-vector divergence, and thus requires a renormalization of the constant coupling of the self-quartic interaction. The third case in which $\Lambda_{2} < \Lambda_{1}$ the results are strongly divergent in the ultraviolet regime where the scheme of renormalization is not applied to remove the infinities. The local limit, when $(\Lambda_{1},\Lambda_{2})\rightarrow \infty$  recovers the usual scalar electrodynamics result, known as Coleman-Weinberg effective potential. Although the integrals are finite in the ultraviolet regime, they do not have an analytical solution, and thus we need a numerical determination of the vacuum properties by a specified set of renormalized parameters. We have calculated the stable minimum point for the regimes of $\Lambda_2 > \Lambda_1$ and $\Lambda_2 = \Lambda_1$, as well as, the effective mass for the radial $h$-scalar field. When $\Lambda_2 > \Lambda_1$, the vacuum is achieved if $\Lambda_{2}$ is greater than $\Lambda_1$, and the minimum stable disappears for numerical value of $\Lambda_{2}$ closer to $\Lambda_{1}$,
as is shown in the potential effective curve in fig. (\ref{fig1}). In the case of $\Lambda_{1}=\Lambda_{2}$, the renormalization leads to the predominant
Coleman-Weinberg term $\sim \phi_{c}^4\,\ln(e^2\,\phi_c^2/\mu^2)$ that supports the result of the effective potential. As perspective for a forthcoming project, the study 
of the effective potential and phase transitions provides an interesting avenue of investigation in nonlocal Gross-Neveu and Nambu-Jona-Lasinio models in $1+2$ dimensions, 
since nonlocality may improve the ultraviolet divergences.     
%


%
\section*{Acknowledgements}
This work was supported by the Conselho Nacional de Desenvolvimento Cient\'ifico e Tecnol\'ogico (CNPq) under grant 305743/2026-0 (GM).

\end{document}